\documentclass[letter]{aa} 
\usepackage{graphicx}
\usepackage{txfonts}
\usepackage{adjustbox} 
\AtBeginDocument{\providecommand{\href}[2]{#2}}
\titlerunning{The BCG–ICL tug-of-war as a universal assembly clock for galaxy clusters}
\authorrunning{R. Ragusa et al.}
\begin{document}

   \title{The BCG–ICL tug-of-war as a universal assembly clock for galaxy clusters}

   \subtitle{Observational dissection of the BCG and the ICL}

   \author{R.~Ragusa\inst{1}\thanks{Corresponding author: rossella.ragusa@inaf.it} \and
          A.~Mercurio\inst{1,2,3} \and
          M.~D'Addona\inst{1,2} \and
          C.~Tortora\inst{1} \and
          M.~Kluge\inst{4} \and
          S.~Brough\inst{5} \and
          M.~Montes\inst{6} \and
          N.~Hatch\inst{7} \and
          S.~L.~Ahad\inst{8,9} \and
          E.~Contini\inst{10} \and
          J.~Golden-Marx\inst{11} \and
          P.~Dimauro\inst{12} \and
          L.~Pecoraro\inst{1,2} \and
          P.~Schipani\inst{1}}

   \institute{Affiliations can be found after the acknowledgements}

   \date{Received XX, XX, XX; accepted  XX,XX,XXXX}

  \abstract
{Separating the brightest cluster galaxy (BCG) from the intracluster
light (ICL) is observationally challenging. We present the first
statistically significant and homogeneous observational study of the
BCG--ICL transition radius ($R_{\rm tr}$), defined as the radius at which
the best-fit S\'ersic models of the two components intersect, for
$\sim$40 systems at $z \leq 0.05$ spanning
$M_{200} \sim 10^{12.5}$--$10^{15.3}$\,$M_\odot$, from compact groups to
massive clusters. We combine deep VST $g$-band imaging from the VEGAS
survey ($\mu_g \sim 29$--$30$ mag arcsec$^{-2}$) with homogeneous
literature estimates obtained with the same method and in the same band.
We find no correlation between $R_{\rm tr}$ and $M_{200}$
($r_{\rm P} = 0.00$, $P$-value $= 0.99$), with a median
$\widetilde{R}_{\rm tr_g} = 23.0 \pm 3.2$ kpc (IQR $[13.4, 46.0]$ kpc;
mean $40 \pm 6$ kpc) and a median transition surface brightness
$\widetilde\mu_{\rm tr_g} = 25.0 \pm 0.2$ mag arcsec$^{-2}$: the
transition scale is independent of the halo potential over nearly three orders
of magnitude in mass, and its large intrinsic scatter reflects local
processes tied to the BCG assembly history and stripping efficiency.
Systems with a higher ICL fraction show brighter transitions
($f_{\rm ICL}$--$\mu_{\rm tr}$: $r_{\rm P} = -0.44$, $P$-value $= 0.01$), and
$R_{\rm tr}$ anti-correlates with the early-type galaxy fraction
($r_{\rm P} = -0.58$, $P$-value $= 0.01$), a quantity fully independent of our
photometric decomposition. Together, $f_{\rm ICL}$, $\mu_{\rm tr}$,
$R_{\rm tr}$, and $f_{\rm ETG}$ act as mutually consistent tracers of the
evolutionary state, a universal assembly clock, of galaxy groups and
clusters.}


   \maketitle


\section{Introduction}\label{sec:intro}
\begin{figure*}
\centering
\includegraphics[width=\textwidth]{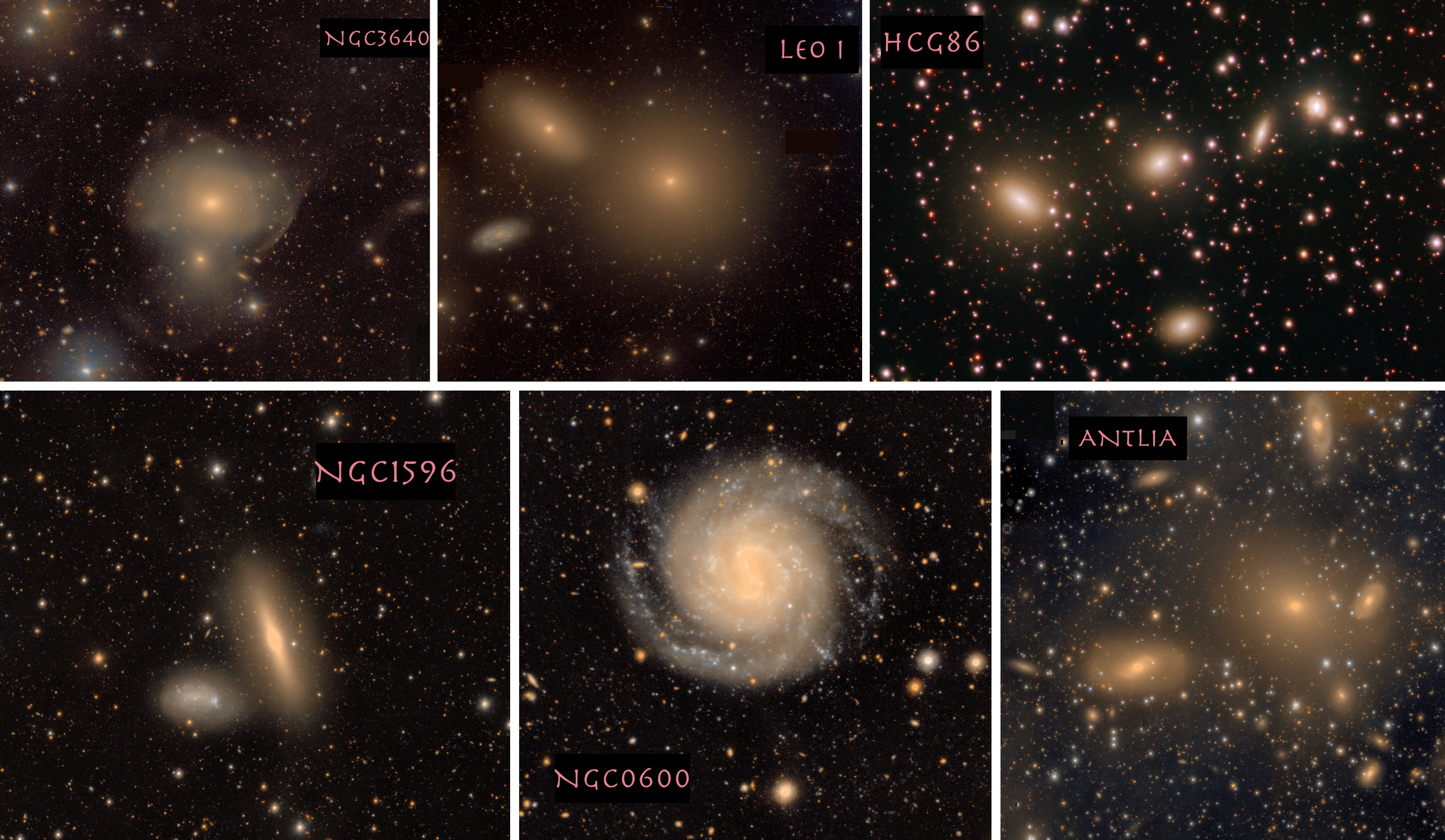}
\caption{VST $g$, $r$, $i$ colour composites of VEGAS targets. Top: NGC\,3640 group (ESO POTW Feb.\ 2026; ESO/Ragusa et al.\ 2023), Leo\,I pair (Ragusa et al.\ 2022), HCG\,86 (ESO POTW Jul.\ 2021; ESO/Ragusa, Spavone et al.\ 2021). Bottom: NGC\,1596 pair and NGC\,0600 (Dorado group), Antlia cluster (BCG NGC\,3268).}
    \label{fig:composite}
\end{figure*}

Since its first prediction and detection in nearby galaxy clusters \citep{zwicky1937ApJ....86..217Z,Zwicky1952PASP...64..242Z}, the intracluster light (ICL) has been recognized as a key component of the stellar mass budget of galaxy groups and clusters \citep{gonzalez2013ApJ...778...14G}. It is a diffuse, extremely low surface brightness (LSB) stellar component \citep[$\mu_V$ $\geq$ 26-27 mag arcsec$^{-2}$; e.g.][]{Rudick2006,Mihos2015} extending over hundreds of kpc, thought to originate from tidal stripping, mergers, and satellite disruption involving the brightest group or cluster galaxy \citep[BGG or BCG; e.g.][]{Murante2007,Contini2014,goldenmarx2025MNRAS.538..622G}. The ICL thus overlaps with the outer stellar envelope of the BCG, making the two components hard to separate \citep[e.g.][]{gonzalez2013ApJ...778...14G,montes2022NatAs...6..308M}.

Recent observational studies have shown that the ICL fraction in luminosity ($f_{ICL} = L_{ICL}/L_{TOT}$, where L$_{TOT}$ = L$_{BCG}$+L$_{ICL}$+ L$_{satellites}$) exhibits a large scatter at fixed virial mass (M$_{200}$), with no clear correlation between them over a wide range of environments  \citep[e.g.][]{RAGUSA2021,Ragusa2022FrASS...952810R,ragusa2023A&A...670L..20R,Sampaio-Santos2021,montes2022NatAs...6..308M,martinezlombilla2023MNRAS.518.1195M}. Cosmological simulations also agree with the high intrinsic scatter for individual systems \citep[e.g.][]{contini2021ApJ...915..106C,ahad2023MNRAS.518.3685A,Brough2024MNRAS.528..771B}. These findings suggest that the build-up of the diffuse stellar component is more strongly regulated by the evolutionary stage and specific assembly history of the system rather than by its total mass alone.

While simulations can separate the BCG and the ICL kinematically \citep[e.g.][]{Dolag2010MNRAS.405.1544D,Pillepich2018}, observations rely on photometry, via isophotal cut-offs \citep[e.g.][]{Zibetti2005} or multi-component SB profile decompositions \citep[e.g.][]{kluge2021ApJS..252...27K,RAGUSA2021,Ragusa2022FrASS...952810R,ragusa2023A&A...670L..20R}, all aiming to identify where the ICL starts to dominate over the BCG light \citep{Brough2024MNRAS.528..771B}.

Then, a physically motivated observable is the transition radius (R$_{tr}$) \citep{Zhang2025arXiv250922780Z}
defined as the galactocentric distance from the BCG at which the surface brightness ($\mu$) contribution of the ICL becomes dominant over that of the galaxy itself. The R$_{tr}$ provides a useful, though approximate, spatial scale marking the onset of the diffuse stellar component and encodes the relative growth of the BCG and the ICL. Observational estimates typically place R$_{tr}$ in the range of $\sim$ 60-80 kpc \citep[e.g.][]{Zibetti2005,montes2021buildup}, while theoretical models predict a broader distribution, from $\sim$ 15 kpc to more than 100 kpc \citep{Brough2024MNRAS.528..771B}, depending on the morphology of the BCG, the ICL-to-BCG stellar mass (or luminosity) ratio, and the dynamical state of the host system \citep[e.g.][]{contini2021ApJ...915..106C, Contini2022ApJ...928...99C}.
Despite the growing interest in the R$_{tr}$ \citep{Zhang2025arXiv250922780Z}, existing observational samples remain limited in size and heterogeneity, often combining data obtained in different photometric bands and analysed with diverse methodologies. This prevents a robust assessment of possible correlations between R$_{tr}$ and global properties of the environment, such as the host halo M$_{200}$, as well as with the relative contribution of the ICL itself.
Here, we present the first homogeneous and statistically significant observational study of the R$_{tr}$ in the local Universe (z $\leq0.05$, see Sec. \ref{sec:method}) and investigate the relationship between R$_{tr}$ and other physical properties of the systems.

\section{Data and methodology}\label{sec:method}

We use deep imaging of 23 systems at $z \leq 0.05$
($10^{12.5} \leq M_{200} \leq 10^{14.5}\,M_\odot$) from the VST Early-type
GAlaxy Survey \citep[VEGAS;][]{Capaccioli2015,IODICE2021Msngr.183...25I},
all observed with VST/OmegaCAM, reduced, and analysed uniformly. We focus on
the $g$ band ($\sim$2.5\,h per target), which reaches
$\mu_g \sim 29$--$30$~mag~arcsec$^{-2}$ ($5\sigma$; $1''\times1''$).
Adding literature measurements obtained with the same method and in the
same band \citep{kluge2021ApJS..252...27K} yields a homogeneous sample of
$\sim$40 systems spanning $10^{12.5} \leq M_{200} \leq 10^{15.3}\,M_\odot$
\citep{ragusa2023A&A...670L..20R}. Following \citet{RAGUSA2021}, the
azimuthally averaged BCG+ICL surface brightness profiles are fitted with two
S\'ersic components, an inner one for the gravitationally bound BCG and an
outer one for the diffuse envelope; $R_{\rm tr}$ is the radius at which they
intersect and $\mu_{\rm tr}$ the surface brightness at that radius. This
photometric transition coincides with the kinematic one in NGC\,3379
\citep{Ragusa2022FrASS...952810R,hartke2022A&A...663A..12H}, although in simulations the two do not necessarily coincide one-to-one \citep{remus2017}; $R_{\rm tr}$ is thus a physically motivated photometric estimator of the BCG--ICL boundary. Subtracting
2D models of the BCG (out to $R_{\rm tr}$) and of all other members gives
residual maps of the ICL, from which
$f_{\rm ICL} = L_{\rm ICL,g}/L_{\rm tot,g}$. Observations, data reduction,
and the decomposition procedure are described in full in
Appendices~\ref{sec:obs} and \ref{subsec:Rtr}, and the statistical analysis (Pearson and Spearman tests) in Appendix~\ref{sec:stat}. Throughout the paper we assume $H_0 = 73$~km~s$^{-1}$~Mpc$^{-1}$, $\Omega_{\rm M} = 0.3$, and $\Omega_\Lambda = 0.7$.

\begin{figure*}
\adjincludegraphics[trim={{0.035\width} 0 0 0},clip,width=0.329\textwidth,height=0.2611\textwidth]{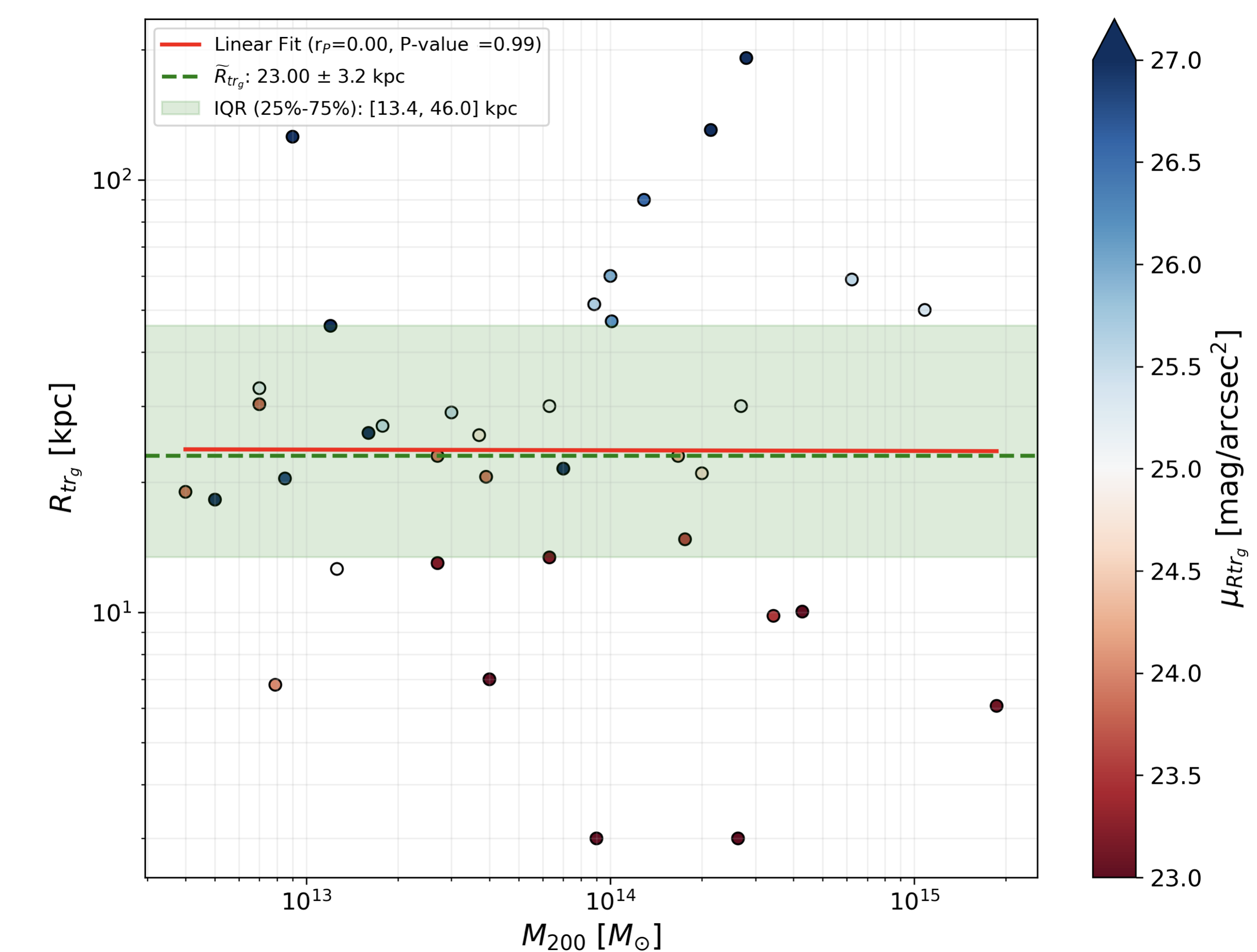}\hfill
\includegraphics[width=0.329\textwidth,height=0.2611\textwidth]{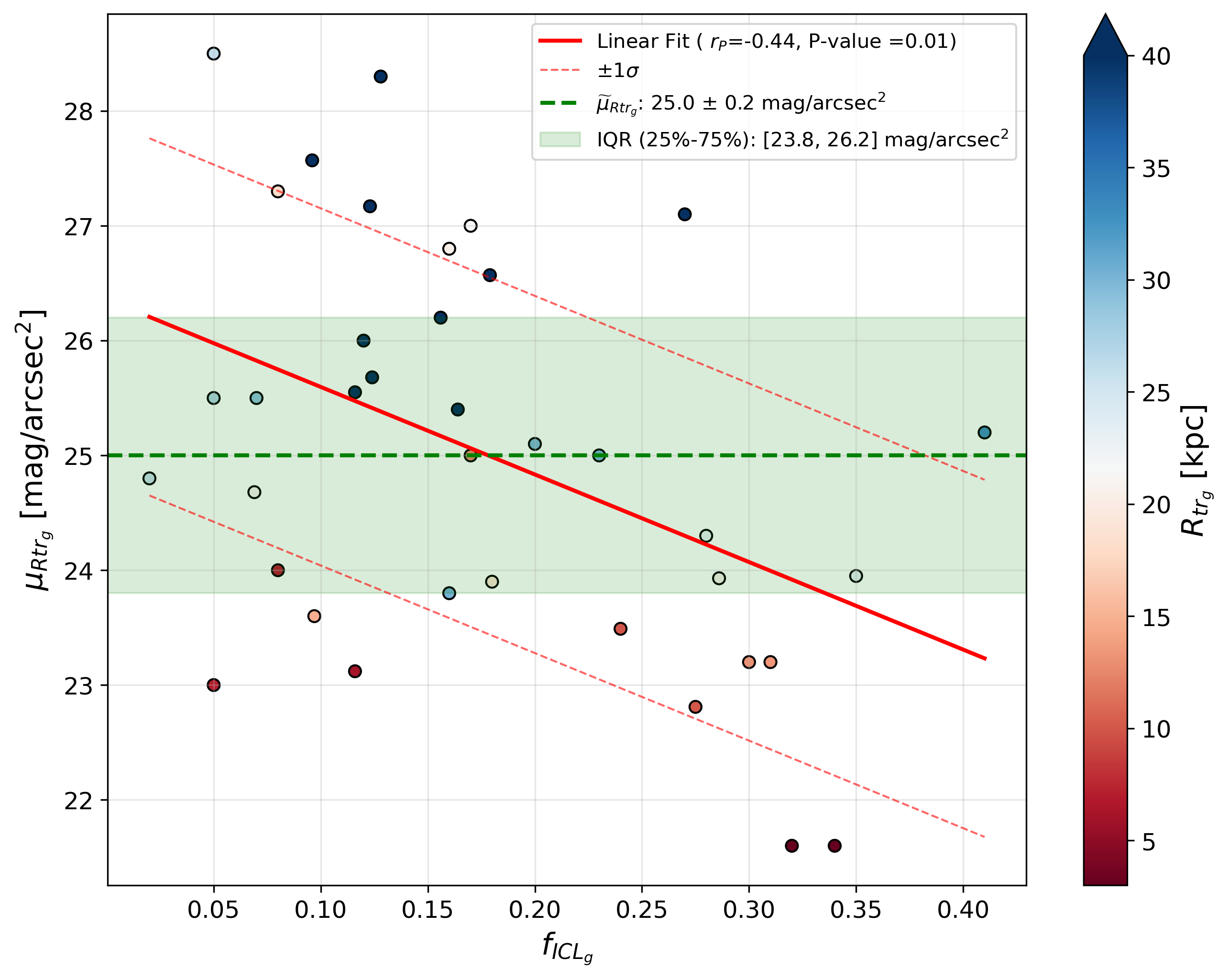}\hfill
\includegraphics[width=0.329\textwidth,height=0.2611\textwidth]{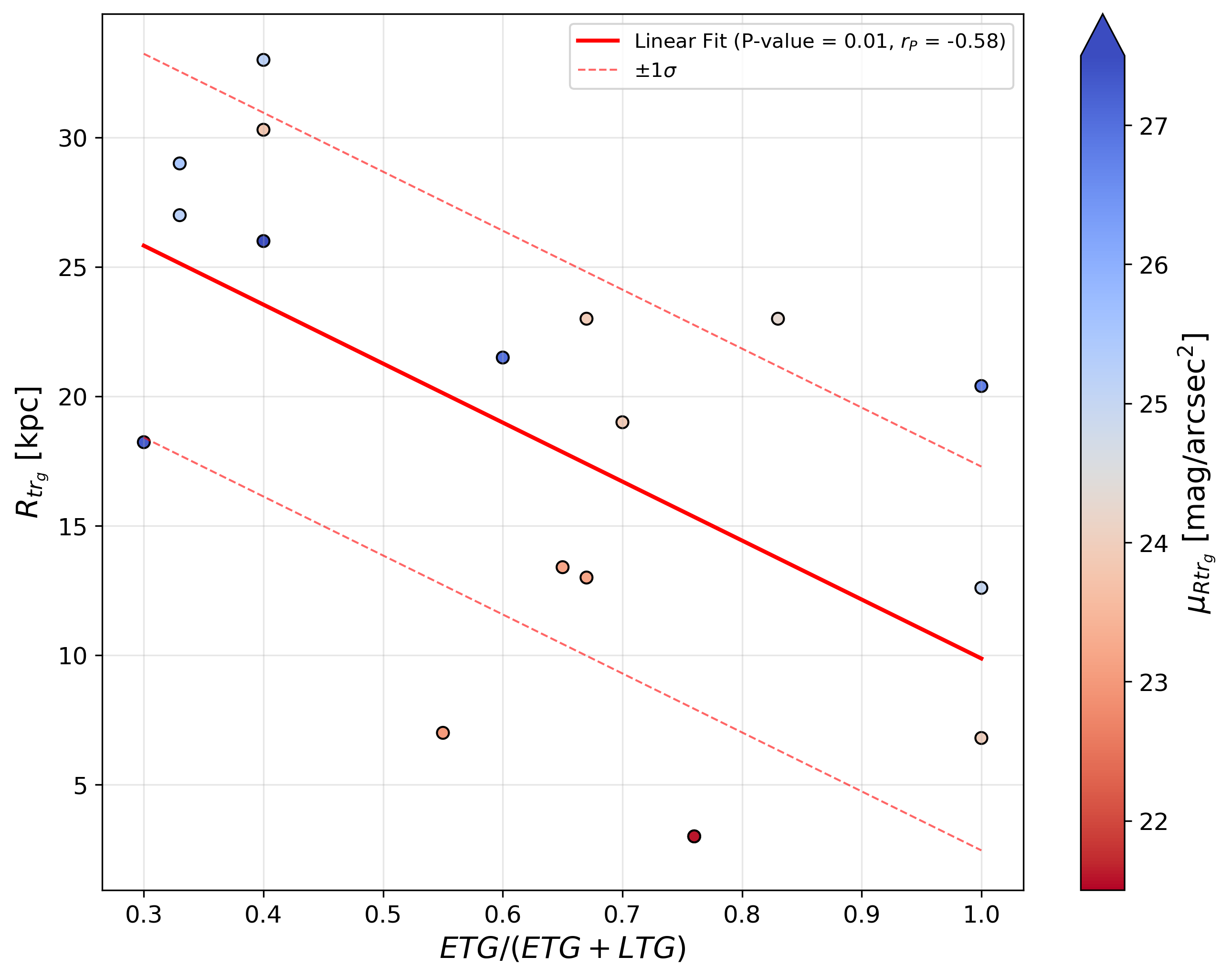}
\caption{Left: $R_{\rm tr}$ vs $M_{200}$, colour-coded by $\mu_{\rm tr}$ (Pearson $r_{\rm P} = 0.00$, $P$-value $= 0.99$; Spearman $r_{\rm S} = 0.05$, $P$-value $= 0.75$); the green dashed line and band mark the median ($\widetilde{R}_{\rm tr} = 23.0 \pm 3.2$~kpc) and the IQR ([13.4, 46.0]~kpc). Centre: $\mu_{\rm tr}$ vs $f_{\rm ICL}$, colour-coded by $R_{\rm tr}$ ($r_{\rm P} = -0.44$, $P$-value $= 0.01$; $r_{\rm S} = -0.39$, $P$-value $= 0.02$); median $\widetilde{\mu}_{\rm tr} = 25.0 \pm 0.2$~mag~arcsec$^{-2}$, IQR [23.8, 26.2]~mag~arcsec$^{-2}$. Right: $R_{\rm tr}$ vs $f_{\rm ETG}$ for the VEGAS systems, colour-coded by $\mu_{\rm tr}$ ($r_{\rm P} = -0.58$, $P$-value $= 0.01$; $r_{\rm S} = -0.58$, $P$-value $= 0.01$). Red solid (dashed) lines: linear fit ($\pm1\sigma$).}
\label{fig:results}
\end{figure*}

\section{Results and Discussion}\label{sec:discussion}

\subsection*{Independence from global halo mass: $R_{\rm tr}$ vs $M_{200}$}\label{M_200}

The crucial result of this study, shown in the left panel of Fig.~\ref{fig:results}, is the absence of a statistically significant correlation between the $R_{\rm tr}$ and the $M_{200}$ of the halo (Pearson $r_{\rm P} = 0.00$, $P$-value $= 0.99$; Spearman $r_{\rm S} = 0.05$, $P$-value $= 0.75$). The $R_{\rm tr}$ values span in a range $\sim$ [5-200] kpc, with a mean value of $\langle R_{\rm tr} \rangle = 40 \pm 6$ kpc, the median value of $\widetilde{R_{\rm tr}} = 23.0 \pm 3.2$~kpc and the interquartile range of $[13.4, 46.0]$~kpc.

Within a purely hierarchical framework based on the halo potential, one would expect more massive clusters to exhibit more extended transition scales \citep[e.g.][]{Kravtsov2012ARA&A..50..353K}. Instead, the distribution of $R_{\rm tr}$ appears nearly flat with respect to $M_{200}$, although showing significant scatter. This result may appear in tension with purely hierarchical scenarios but is consistent with models where the ICL is dominated by more stochastic processes linked to the central galaxy and its merging history, such as tidal stripping and the disruption of massive satellites, rather than the total system mass. In this context, the large scatter in $R_{\rm tr}$ is also consistent with the findings of \citet{kluge2020ApJS..247...43K}, who showed that bumpier SB profiles, indicative of more active, unrelaxed accretion histories, correlate with a higher presence of merger signatures. Importantly, not only the occurrence of mergers but also their
mass ratio plays a role in setting $R_{\rm tr}$
\citep{kluge2023ApJS..267...41K}: as demonstrated in
\citet{hilz2013MNRAS.429.2924H}, major mergers preferentially deposit stellar
mass at smaller galactocentric radii than minor mergers, owing
to a more efficient dynamical friction acting on a more massive
infalling satellites. This mass-ratio dependence contributes
to the observed scatter in $R_{\rm tr}$ independently of the
global halo mass, reinforcing the interpretation that the
transition radius is set by the stochastic nature of the individual
accretion events rather than by the total system mass.
This result parallels the absence of any trend between $f_{\rm ICL}$ and $M_{200}$ found by \citet{ragusa2023A&A...670L..20R} for the same sample: here we show that $R_{\rm tr}$ does not track the halo mass either. The median value of $\widetilde{R_{\rm tr}}  = 23.0 \pm 3.2$~kpc (and its IQR = [13.4, 46.0] kpc) found here thus acts as a sort of natural scale for the BCG, independent of the final size of the host cluster.
This conclusion is further supported by \citet{Contini2022ApJ...928...99C} and \citet{contini2024A&A...692L...9C}, whose FEGA semi-analytic model predicts an $R_{\rm tr}$ to be independent of both the BCG+ICL mass and the halo mass, with a mean value of $60 \pm 40$~kpc, in general agreement with our estimates of the $\langle R_{\rm tr} \rangle$ = $40 \pm 6$ kpc, and in the same range of M$_{200}$.
A BCG--ICL transition has also been detected at $\sim70$~kpc in MACS~J1149.5$+$2223 ($z=0.544$; \citealt{Gonzalez2021MNRAS.507..963G}). Moreover, by stacking DES imaging of $>4000$ clusters at $0.2<z<0.5$, \citet{Zhang2025arXiv250922780Z} found a dip in the logarithmic slope of the central galaxy profile at 40--60~kpc, associated in IllustrisTNG with shells and accretion streaks at the boundary between the central galaxy and the actively accreting ICL, i.e. physically analogous to our $R_{\rm tr}$, and with no significant dependence on $M_{200}$. Overall, the lack of a systematic dependence on
$M_{200}$ observed in our work represents a robust and general result, providing evidence that
$R_{\rm tr}$ traces a physical scale associated with the BCG and its extended stellar halo
region, rather than the scale of the cluster potential.

\subsection*{The $f_{\rm ICL}$--$\mu_{\rm tr}$ correlation: the role of stripping efficiency}\label{icl_rtr}

In the central panel of Fig.~\ref{fig:results} we observe a clear, statistically significant anti-correlation between the $g$-band ICL fraction and the surface brightness at the transition radius (Pearson $r_{\rm P} = -0.44$, $P$-value $= 0.01$; Spearman $r_{\rm S} = -0.39$, $P$-value $= 0.02$): as $f_{\rm ICL}$ increases, the surface brightness at the transition becomes brighter. This behavior is physically intuitive: a higher production of ICL, driven by more efficient stripping processes or a more active merging history, leads to a more extended and diffuse distribution of the unbound stellar component, which begins to dominate the light profile at closer distances to the center. This seems to suggest that the $f_{\rm ICL}$ acts as a true evolutionary clock of the system \citep{kimmig2025A&A...700A..95K}. Clusters with high $f_{\rm ICL}$ can be characterized as mature systems that have undergone intense tidal stripping so that the BCG-ICL transition occurs at lower radii and brighter surface brightness. Conversely, in systems with lower $f_{\rm ICL}$, the stellar profile of the BCG dominates out to larger radii, and the transition occurs in regions of lower surface brightness.
The color-coding by $R_{\rm tr}$ in the central panel of Fig.~\ref{fig:results} further highlights this, showing that systems with small $R_{\rm tr}$ (red) cluster in the high-$f_{\rm ICL}$ and low-$\mu_{\rm tr}$ zone. The smaller $R_{\rm tr}$ of our local sample with respect to the higher-$z$ values quoted above (40--70~kpc) may, with due caution given the different methods, reflect the same trend: lower-redshift systems are on average more evolved, so the transition moves inward as the cluster matures. Furthermore, the existence of such a clear correlation suggests that the BCG and ICL components are related during cluster evolution, in line with the findings of \citet{Gonzalez2007} regarding the difficulty of drawing a sharp boundary between the two. Finally, this opens the concrete possibility of using $R_{\rm tr}$ and $\mu_{\rm tr}$ as observational tracers of cluster assembly: systems with evidence of recent accretion of substructures, i.e. pre-processing \citep[e.g.][]{ragusa2025A&A...701A..38R}, should exhibit higher $f_{\rm ICL}$ values and lower radius transitions. This is in agreement with simulations indicating that a significant fraction of the ICL forms during major merging events and group pre-processing \citep{Rudick2011,contini2024A&A...692L...9C}.

\subsection*{The Evolutionary Scenario: Insights from the Morphological Fraction}\label{etg}

Since $R_{\rm tr}$, $f_{\rm ICL}$, and $\mu_{\rm tr}$ all derive from the same photometric decomposition, we test the scenario with an independent diagnostic, investigating the relation between the
transition radius and the fraction of massive ($M_B \leq -16$) early-type
galaxies, defined as $f_{\rm ETG}=N_{\rm ETG}/N_{\rm TOT}$,
excluding dwarf galaxies in order to minimize mass-dependent
completeness effects. The early-type galaxy fraction is
widely recognized as a tracer of the dynamical maturity of
galaxy systems through the morphology--density relation
\citep{Dressler1980,Postman2005ApJ...623..721P}. Moreover,
\citet{ragusa2023A&A...670L..20R} showed that environments
hosting a larger diffuse stellar component tend to display
higher ETG fractions, suggesting a close connection between
the build-up of the ICL and the progressive morphological
transformation of cluster members.

The right panel of Fig.~\ref{fig:results} shows the transition radius as a
function of $f_{\rm ETG}$. A statistically significant
anti-correlation is observed (Pearson $r_{\rm P} = -0.58$, $P$-value $= 0.01$; Spearman $r_{\rm S} = -0.58$, $P$-value $= 0.01$), with
$R_{\rm tr}$ decreasing from $\sim25$--$30$ kpc in systems
where the galaxy population is still relatively rich in
late-type galaxies ($f_{\rm ETG}\sim0.3$--$0.4$), down to
values below $\sim10$ kpc in environments almost entirely
dominated by early-type galaxies ($f_{\rm ETG}\simeq1$).

The colour-coding by $\mu_{\rm tr}$ adds a further layer
of physical information: systems at low $f_{\rm ETG}$ and
large $R_{\rm tr}$ display cool tones
($\mu_{\rm tr} \gtrsim 25$--$27$~mag~arcsec$^{-2}$),
reflecting faint and spatially extended transitions, while
data points at high $f_{\rm ETG}$ and small $R_{\rm tr}$
are dominated by warm tones
($\mu_{\rm tr} \lesssim 22$--$24$~mag~arcsec$^{-2}$),
indicative of bright and compact transition regions. This three-way trend independently corroborates the $f_{\rm ICL}$--$R_{\rm tr}$--$\mu_{\rm tr}$ correlations.

Taken together, these results delineate a coherent
evolutionary picture. In dynamically younger environments,
where a substantial fraction of galaxies still retain
late-type morphologies, the diffuse stellar component
remains relatively sparse and spatially extended.
Consequently, the transition between the BCG halo and the
ICL occurs at large radii and low surface brightness
levels. As the system evolves through hierarchical
accretion, repeated interactions progressively transform
late-type galaxies into early-type systems while
simultaneously depositing stars into the diffuse component.
The cumulative growth of the ICL increases its relative
contribution to the total light budget and causes the
transition between the galaxy halo and the diffuse stellar
component to move inward, producing both smaller values of
$R_{\rm tr}$ and brighter $\mu_{\rm tr}$.

This picture is supported by the magnitude gap $M_{14}$ between the BCG and the fourth brightest member, an independent tracer of assembly history: larger gaps mark earlier-assembled, more relaxed systems with higher ICL fractions \citep{goldenmarx2025MNRAS.538..622G,kimmig2025A&A...700A..95K}. Notably, the BCG stellar mass within $\sim30$--$80$~kpc, overlapping our transition region, shows the strongest correlation with $M_{14}$ \citep{goldenmarx2025MNRAS.538..622G}, suggesting that the BCG--ICL interface retains a memory of the hierarchical assembly of the central galaxy.

\section{Conclusions}
The combination of these results allows us to delineate the
following scenario: (i) the scale of the transition radius is
determined by local processes linked to the BCG rather than
the halo mass, contradicting simple models based on the virial
radius; (ii) the distribution and extent of the ICL are likely
modulated by the accretion history and the efficiency of
stripping processes; (iii) the quantities $f_{\rm ICL}$,
$\mu_{\rm tr}$, and $R_{\rm tr}$ are correlated and can be
employed as probes of the evolutionary state of clusters;
(iv) this evolutionary picture is independently confirmed by
a statistically significant anti-correlation between
$R_{\rm tr}$ and the early-type galaxy fraction $f_{\rm ETG}$
($r_{\rm P} = -0.58$, $P$-value $= 0.01$), independent of our decomposition, showing that the trend reflects a genuine link between the BCG--ICL transition and the morphological evolution of the host.

Physically, as a system matures through repeated stripping and mergers, the ICL becomes concentrated enough \citep{yoo2024ApJ...965..145Y} to dominate over the outer BCG profile at smaller, brighter radii: the transition moves inward not because the BCG shrinks, but because the ICL progressively submerges its light (the BCG--ICL tug-of-war). In this sense, while $L_{\rm ICL}/L_{\rm BCG}$
acts as an evolutionary clock of the system, $\mu_{\rm tr}$,
$R_{\rm tr}$, and $f_{\rm ETG}$ together encode the stage of
this competition at the moment of observation, providing
a set of independent and mutually consistent probes of the
assembly history of galaxy groups and clusters.
Finally, while the BCG--ICL transition radius studied here is governed by local
assembly processes and is independent of $M_{200}$, simulations
predict that the outer edge of the ICL can
trace the splashback radius of the host halo and thus encodes
information on the recent mass accretion rate \citep{deason2021MNRAS.500.4181D}.
Detecting this outer stellar boundary observationally, which
requires reaching $\mu \gtrsim 32$ mag arcsec$^{-2}$ at projected
distances $\gtrsim 1$~Mpc, represents a compelling science case for
new facilities such as the Vera C. Rubin Observatory, the
Nancy Grace Roman Space Telescope, and \textit{Euclid}.

\bibliographystyle{aa}
\bibliography{photometry}

\begin{appendix}

\section{Observations and data analysis}\label{sec:obs}

In this work, we take advantage of the data from the deep and multi-band VST Early-type GAlaxy Survey \citep[VEGAS; ][]
{Capaccioli2015,IODICE2021Msngr.183...25I}, based on observations obtained with the ESO VLT Survey Telescope (VST), a 2.6-m optical telescope located at Cerro Paranal, Chile \citep{Schipani2012}. The VST is equipped with OmegaCAM, providing a $1^{\circ} \times 1^{\circ}$ field of view and a pixel scale of $0.21$~arcsec~pixel$^{-1}$.
Data reduction was performed using either the AstroWISE \citep{McFarland2013,Venhola_2017} or the VST-Tube \citep{Grado2012} pipelines, which provide consistent results. The observing strategy, data reduction procedures, and background subtraction techniques, crucial for LSB studies, are described in detail in previous VEGAS papers \citep[e.g.][]{Spavone2017b,Iodice_2020,RAGUSA2021}.
All targets were observed in the {\it g} and {\it r} bands, with a subset also having {\it u} and/or {\it i} imaging. In this work, we focus on the {\it g} band, the most efficient OmegaCAM filter \citep{kuijken2011Msngr.146....8K}. The total integration time in {\it g} band is $\sim$2.5~h per target, reaching a surface brightness limit of $\mu_g \sim 29$-30~mag~arcsec$^{-2}$ ($5\sigma$ ; $1"\times1"$). This depth is approximately six magnitudes fainter than the $g$-band night-sky brightness at ESO-Paranal \citep[$\sim 22.5$~mag~arcsec$^{-2}$;][]{desai2012ApJ...757...83D}.

The VEGAS sample in this work consists of 23 systems in the local Universe ($z \leq 0.05$), spanning the mass range
$10^{12.5} \leq M_{200} \leq 10^{14.5} M_{\odot}$, all observed, reduced, and analyzed uniformly. The combination of our dataset with literature measurements obtained through the same methodology and in the same photometric band \citep{kluge2021ApJS..252...27K} yields a homogeneous and statistically significant sample of $\sim$ 40 different systems. This allows us, for the first time, to explore how the spatial extent of the diffuse stellar component scales with both the global environment and the relative prominence of the ICL.
A detailed description of the full sample (VEGAS and literature) spanning the mass range
$10^{12.5} \leq M_{200} \leq 10^{15.3} M_{\odot}$ in the local Universe, their selection, and properties can be found in \citet{ragusa2023A&A...670L..20R} and \citet{kluge2021ApJS..252...27K}.

The surface photometry analysis of the galaxies in our dataset is based on the procedure described in detail in \citet{RAGUSA2021}.
The main preliminary steps are: {\it i)} 2D model and subtraction of bright stars, whose scattered light could contaminate the diffuse and very faint light of the BCG plus the ICL component; {\it ii)} determination of the limiting radius of the photometry, $R_{lim}$, where the galaxy light blends into the background, using circular annuli centered on the BCG (BGG). The average value of the flux beyond this radius is taken into account as an estimate of the residual background fluctuations and subtracted when computing the light radial profiles of galaxies.

\section{Photometric dissection of the BCG and ICL}\label{subsec:Rtr}

\begin{figure}
\centering
\includegraphics[width=\hsize]{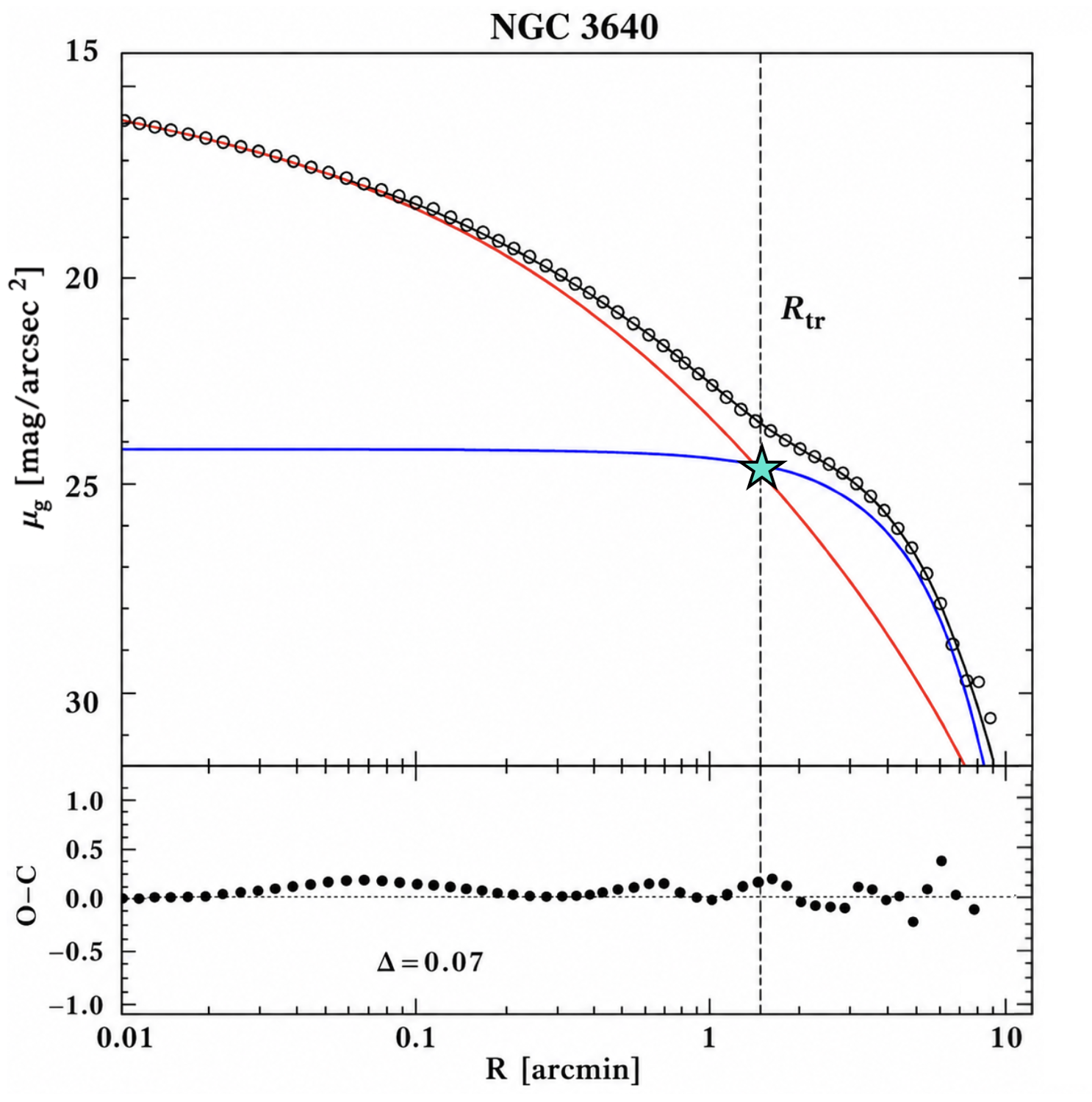}
\caption{{\it Top panel}: Surface brightness profile of NGC 3640 in the $g$ band and its decomposition into two S\'ersic components. Open circles show the observed azimuthally averaged profile, while the black solid line represents the best-fitting two-component S\'ersic model. The inner component (red line) describes the light distribution associated with the BCG, whereas the outer component (blue line) accounts for the diffuse light. The vertical dashed line marks the location of the transition radius, $R_{\rm tr}$, corresponding to the intersection (cyan star), between the two S\'ersic components, where the outer envelope starts to dominate the total light distribution. {\it Bottom panel}: residuals between the observed profile and the best-fitting model.}
\label{3640}
\end{figure}

Even if separating the BCG, in particular its bound stellar halo, and the unbound ICL is challenging, several photometric approaches seek to accomplish this task \citep[see review in][]{montes2022NatAs...6..308M}. A widely adopted method is the 1D or 2D multi-component decomposition of the BCG light, which allows distinguishing the central bright regions from the outer stellar envelope and diffuse ICL \citep[e.g.][]{Gonzalez2007,Kravtsov2018AstL...44....8K,Zhang2019ApJ...874..165Z,kluge2020ApJS..247...43K,montes2021buildup,ahad2025A&A...702A.271A}. By fitting empirical modeles to the BCG+ICL light, this technique allows us to infer the $R_{tr}$ as the transition between the inner, gravitationally bound regions and the extended and faint ICL component. This method has already been applied to VEGAS images \citep{Iodice_2020,Spavone_2020,RAGUSA2021,Ragusa2022FrASS...952810R,ragusa2023A&A...670L..20R}. The main steps used to derive the $R_{tr}$ and the  $f_{ICL}$
in the $g$ band are summarized below.

\begin{itemize}
\item {\it $R_{tr}$ estimate}: azimuthally-averaged BCG\,+\,ICL surface brightness
profiles are extracted from the sky-subtracted $g$-band images (by using IRAF ellipse package or the analogous photutils library) and fitted with a
multi-component model consisting of two S\'ersic functions: an inner component
describing the BCG's gravitationally bound stellar body, and an outer component
tracing the extended and diffuse envelope. The transition radius $R_{tr}$ is then
defined as the galactocentric distance at which the two S\'ersic profiles intersect: beyond $R_{tr}$, the outer component dominates and the light is attributed to the ICL.
The fitting extends out to the limiting surface brightness reached by the VEGAS
images ($\mu_{\rm lim} \sim 29$--$30\ \rm mag\ arcsec^{-2}$). A 2D BCG model
out to $R_{tr}$ is then subtracted from the original image.
The robustness of this photometric approach descibed in \citet{RAGUSA2021} was independently validated in \citet{Ragusa2022FrASS...952810R}, where the
transition radius derived for NGC\,3379, the BCG of the Leo I group, via multi-component decomposition was found
to coincide with the kinematically-defined transition identified by
\citet{hartke2022A&A...663A..12H} from stellar population and planetary nebula kinematics,
providing direct evidence that the S\'ersic intersection traces a physically
meaningful boundary between the stars of the galaxy and the surrounding diffuse envelope.
We note, however, that \citet{remus2017} showed in simulations that the photometric division obtained via multi-component S\'ersic decomposition does not necessarily coincide with the kinematic transition between the BCG and the ICL in a one-to-one fashion. The $R_{\rm tr}$ derived here should therefore be regarded as a physically motivated photometric estimator of this boundary, rather than a precise kinematic separator.
An example of the $R_{\rm tr}$ estimation for one of our targets is presented in Fig.~\ref{3640}.

\item {\it Residual images}: the same approach is applied to other galaxy members out to $R_{lim}$; subtracting all 2D galaxy models yields residual maps tracing the spatial distribution of the ICL, which is then used to compute its integrated luminosity, L$_{ICL,g}$.

\item {\it ICL fraction}: $f_{ICL} = L_{ICL,g} / L_{tot,g}$, where $\mathrm{L_{tot,g}}$ is the total luminosity of the system, including all galaxies plus the ICL. Errors account for photometric calibration, background RMS (Root Mean Square), and Poisson flux uncertainties\footnote{$err_{mag}= \sqrt{{(2.5/(flux \times \ln(10)))}^2 \times [(err_{flux}+err_{sky})^2] + err_{zp}^2}$, where $err_{sky}$ is the background RMS, N the number of pixels used in the isophote fit, $err_{zp}$ the calibration error, and $err_{flux}=\sqrt{flux/(N-1)}$ the poissonian error.}.
\end{itemize}

Therefore, $L_{ICL}$ takes into account the total contribution from the diffuse ICL beyond $R_{tr}$, which, by definition, is still affected by the light from the outermost part of the BCG's stellar envelope. At the same time, the light belonging to the ICL that in projection overlaps with the BCG light within the region inside $R_{tr}$ is not included in the estimate. These two issues tend, however, to approximately balance each other, albeit not perfectly, making the photometric quantities estimated before and beyond $R_{tr}$ roughly robust \citep{RAGUSA2021, Ragusa2022FrASS...952810R, ragusa2023A&A...670L..20R,Brough2024MNRAS.528..771B}.
A comprehensive presentation of surface photometry for all the 23 VEGAS systems (profiles, colors, integrated magnitudes) not yet published in the literature \citep[i.e. those not presented in ][]{RAGUSA2021,Ragusa2022FrASS...952810R,Spavone2017a,Spavone2018,Iodice2016,Raj_2020, Iodice_2020, Iodice2017a,Iodice2017b, spavone2024A&A...689A.306S} will be given in a forthcoming paper (Ragusa et al., in preparation). Here, we focus on the ICL radial range estimates for this large, homogeneous sample of groups and clusters.

\section{Statistical analysis and virial masses}\label{sec:stat}

Correlations between $R_{\rm tr}$, $M_{200}$, $f_{\rm ICL}$, $\mu_{\rm tr}$, and $f_{\rm ETG}$ were assessed with both Pearson (parametric) and Spearman (non-parametric, rank-based) correlation tests, to ensure that the reported trends are not driven by non-linearity or by outliers. Linear fits and their $\pm1\sigma$ uncertainty regions were computed for the significant correlations ($f_{\rm ICL}$--$\mu_{\rm tr}$ and $R_{\rm tr}$--$f_{\rm ETG}$); $P$-values below 0.05 were considered statistically significant. Virial masses of the VEGAS systems are those compiled in Table~1 of \citet{ragusa2023A&A...670L..20R}, with $f_{\rm ICL}$, $R_{\rm tr}$, and $M_{200}$ of the Hydra~I cluster from \citet{spavone2024A&A...689A.306S}. For the literature clusters, $M_{200}$ is taken from \citet{kluge2020ApJS..247...43K} when available, or otherwise estimated from the velocity dispersion of the member galaxies reported therein, following \citet{Munari2013MNRAS.430.2638M}.

\end{appendix}

\begin{acknowledgements}
R.R.\ acknowledges financial support through INAF-WEAVE StePS funds and through PRIN-MIUR 2020SKSTHZ.  R.R. acknowledges Dr. E. Iodice, Dr. M. Spavone, and Prof. M. Paolillo. Based on data collected with the INAF VST telescope at the ESO Paranal Observatory.
\end{acknowledgements}

\section*{Affiliations}
{\small
\begin{list}{}{\setlength{\leftmargin}{1.2em}\setlength{\labelwidth}{1em}\setlength{\itemsep}{0pt}\setlength{\parsep}{0pt}}
\item[$^{1}$] INAF -- Astronomical Observatory of Capodimonte, Salita Moiariello 16, 80131 Naples, Italy
\item[$^{2}$] Universit\`a di Salerno, Dipartimento di Fisica ``E.R. Caianiello'', Via Giovanni Paolo II 132, 84084 Fisciano (SA), Italy
\item[$^{3}$] INFN -- Gruppo Collegato di Salerno -- Sezione di Napoli, Dipartimento di Fisica ``E.R. Caianiello'', Universit\`a di Salerno, Via Giovanni Paolo II 132, 84084 Fisciano (SA), Italy
\item[$^{4}$] Max Planck Institute for Extraterrestrial Physics, Giessenbachstrasse 1, 85748 Garching, Germany
\item[$^{5}$] School of Physics, University of New South Wales, Sydney, NSW 2052, Australia
\item[$^{6}$] Institute of Space Sciences (ICE, CSIC), Spain
\item[$^{7}$] School of Physics and Astronomy, University of Nottingham, University Park, Nottingham NG7 2RD, UK
\item[$^{8}$] Waterloo Centre for Astrophysics, University of Waterloo, Waterloo, ON N2L 3G1, Canada
\item[$^{9}$] Department of Physics and Astronomy, University of Waterloo, 200 University Avenue West, Waterloo, Ontario N2L 3G1, Canada
\item[$^{10}$] Department of Astronomy and Yonsei University Observatory, 50 Yonsei-ro, Seodaemun-gu, Seoul 03722, Republic of Korea
\item[$^{11}$] School of Physics and Astronomy, University of Nottingham, Nottingham NG7 2RD, UK
\item[$^{12}$] INAF—Osservatorio Astronomico di Roma, via di Frascati 33, I-00078 Monte Porzio Catone, Italy
\end{list}}

\end{document}